\documentclass[12pt]{article}

\usepackage{newtxtext,newtxmath}

\usepackage{placeins}
\usepackage{comment}

\usepackage{mathtools}
\DeclarePairedDelimiter{\abs}{\lvert}{\rvert}

\usepackage{graphicx}%
\usepackage[left]{lineno}
\usepackage{siunitx}
\usepackage{hyperref}
\hypersetup{
    colorlinks=true,
    allcolors=blue
    }

\usepackage{caption}
\usepackage[letterpaper,margin=1in]{geometry}
\graphicspath{{Figures/}}

\renewenvironment{abstract}
	{\quotation}
	{\endquotation}

\date{}

\makeatletter
\renewcommand{\fnum@figure}{\textbf{Figure \thefigure}}
\renewcommand{\fnum@table}{\textbf{Table \thetable}}
\makeatother

\usepackage{scicite}

\usepackage{url}

\def\scititle{
	Non-volatile control of surface acoustic waves
}
\title{\bfseries \boldmath \scititle}

\author{
	Joel~Billermann$^{1\ast\dagger}$,
	Sebastian~Walfort$^{1\dagger}$,
	Matthias~Weiß$^{2}$,
    Niklas~Vollmar$^{3}$,\and
    Hubert~J.~Krenner$^{2\ast}$,
    Martin~Salinga$^{1,3\ast}$\and
	\small$^{1}$Institute of Materials Physics, University of Münster, Münster, Germany.\and\
	\small$^{2}$Institute of Physics, University of Münster,  Münster, Germany.\and\
    \small$^{3}$Chair of Materials for Advanced Electronics, RWTH Aachen University, Aachen, Germany.\and
	\small$^\ast$Corresponding author. Email: joel.billermann@uni-muenster.de,\and
    \small krenner@uni-muenster.de,
    martin.salinga@uni-muenster.de\and
	\small$^\dagger$These authors contributed equally to this work.
}

\begin{document}

\maketitle

\begin{abstract} \bfseries \boldmath
Surface acoustic waves facilitate compact radio-frequency signal processing, but reconfiguring acoustic devices generally requires sustained external control. In contrast, non-volatile electronic and photonic memories retain programmed states without continuous power. Here, we demonstrate non-volatile control of surface acoustic waves using thin films of phase change materials. Switching between amorphous and crystalline states changes their electrical conductivity and thereby their acoustoelectric interaction with propagating waves. Ge$_2$Sb$_2$Te$_5$ enables programmable attenuation, whereas GeTe provides low-loss phase modulation. We exploit the latter to realize switchable reflectors for freely propagating waves and Mach–Zehnder interferometers for guided waves. Writing the acoustic response directly into a persistent material state enables reconfigurable control of wave propagation in  radio-frequency circuits.
\end{abstract}


\newpage

\subsection*{Introduction}
\noindent
Coherent analog signal processing at gigahertz frequencies is fundamentally limited by the size of conventional radio-frequency (RF) components. At these frequencies, electro-magnetic wavelengths are on the centimeter scale. This means that distributed circuit elements, such as resonators, delay lines, and filters, occupy large areas. Moreover, RF systems often rely on fixed-function components, whose reconfiguration requires additional circuitry and/or sustained external control. Combining compact device dimensions with persistent programmability thus remains a major challenge in analog RF signal processing.

Surface acoustic wave (SAW) devices offer a natural route to overcome the size constraints. Due to their low propagation velocity (on the order of $10^3\,\mathrm{m/s}$), their wavelengths are approximately five orders of magnitude shorter than those of guided electromagnetic waves at the same frequency ($3\,$\textmu m versus $20\,\mathrm{cm}$ at $1\,\mathrm{GHz}$). This has established SAWs as a mature technology platform for sensors \cite{Damico1989,Mandal2022} and RF filters \cite{Morgan2007,Mahon2017}, while also enabling applications in quantum technologies \cite{Hermelin2011,Mcneil2011,Weiss2014,Gustafsson2014,Satzinger2018} and fundamental physics experiments \cite{Shaju2025}. In recent years, the potential for miniaturization has motivated the development of all-acoustic RF signal processing \cite{Hackett2021}, integrated phononic circuits \cite{Bicer2024,Yao2025,Xu2025}, and active acoustic components such as SAW phonon lasers \cite{Wendt2026}. Realizing the full potential of integrated acoustic circuits requires programmable control over acoustic wave propagation \cite{Krenner2026}. Such programmability is also desirable in established SAW technologies, particularly in modern RF front ends, where the increasing number of frequency bands drives the demand for reconfigurable acoustic devices \cite{Hagelauer2023}.
 
Introducing non-volatile functionality into SAW devices would allow their acoustic response to be programmed and retained without continuous control. However, existing approaches to controlling SAW amplitude and phase generally require sustained electrical, magnetic, or temperature fields \cite{Yang2021,Puebla2022,Yamaguchi1980,Mueller2005,Xu2025_2,Xu2025} (see Supplementary Text for more details). Electroacoustic modulation, for example, uses electric fields to alter the elastic properties of the piezoelectric substrate or waveguide, thereby changing SAW propagation \cite{Shao2022}. In contrast, acoustoelectric modulation exploits the interaction between the electric field accompanying a SAW and mobile charge carriers in a nearby semiconducting material, whose conductivity can be tuned through an applied gate voltage \cite{Parmenter1953,Rotter1998}. Recently, non-volatile electronic memory has been integrated with acoustoelectric SAW phase shifters, allowing programmed electrical states to be retained, but the resulting phase shifts still require a continuously applied bias voltage and current \cite{Zhang2026}. These approaches highlight the challenge of controlling SAW propagation through a material state, without requiring sustained external fields.

Phase change materials (PCMs) are a promising material system for achieving non-volatile acoustic control. Widely used in electronic memories and increasingly explored for integrated photonic devices, these materials can be reversibly switched between amorphous and crystalline states with strongly contrasting physical properties \cite{Meinders2006,Wuttig2007,Choe2017}. In this study, we leverage the substantial electrical conductivity contrast between these states to tune the acoustoelectric interaction between thin PCM films and propagating SAWs. Since this interaction influences both attenuation and propagation velocity, the programmed material state can determine the amplitude or phase of the acoustic wave without requiring continuous external control. The material states are programmed using short (optical) heating pulses.

We demonstrate this concept using two complementary PCMs. Ge$_2$Sb$_2$Te$_5$ enables programmable attenuation, whereas GeTe provides low-loss phase modulation. Building on the latter, we realize switchable reflectors for freely propagating SAWs and extend phase control to guided SAWs. Finally, we combine two waveguide phase modulators in a Mach–Zehnder interferometer to achieve continuously tunable acoustic transmission through interference. Together, these demonstrations extend non-volatile programmability from electronic and photonic devices to acoustic circuits, enabling non-volatile control of wave propagation.

\FloatBarrier
\subsection*{Non-volatile acoustoelectric control}

\begin{figure}[pht]
    \centering
    \includegraphics[width=1\textwidth]{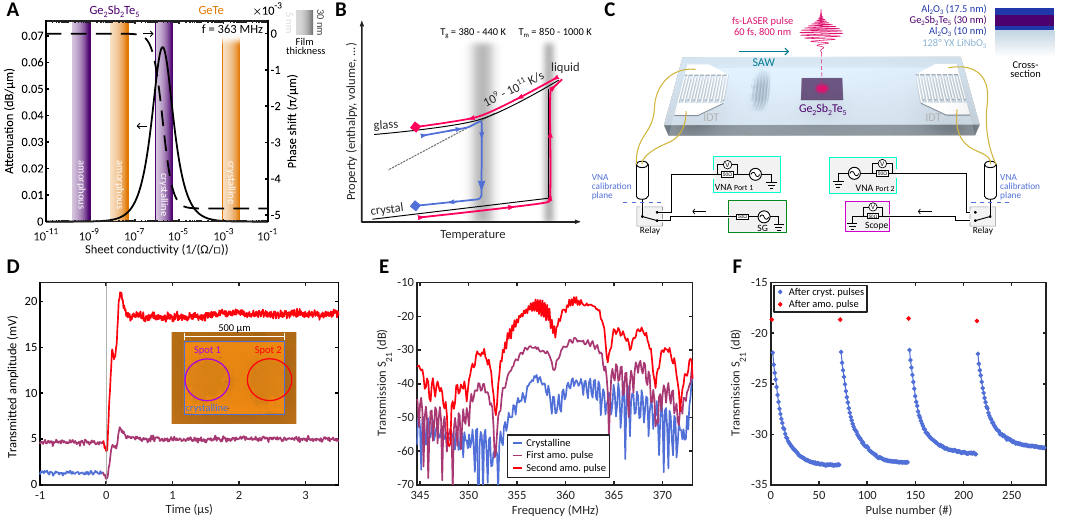}
    \caption{\textbf{Non-volatile attenuation control using Ge$_2$Sb$_2$Te$_5$:}
    \textbf{A} ``Acoustoelectric map'' showing attenuation and phase shift versus sheet conductivity, highlighting both PCMs. Electrical properties of Ge$_2$Sb$_2$Te$_5$ were taken from \cite{Kato2005}, while those of GeTe were measured in this work.
    \textbf{B} Amorphization and crystallization illustrated through temperature dependent material properties. Amorphization requires melting and rapid quenching to suppress crystallization, whereas recrystallization requires heating to intermediate temperatures for several tens of nanoseconds.
    \textbf{C} Ge$_2$Sb$_2$Te$_5$ amplitude modulator for freely propagating SAWs, showing the frequency- and time-domain measurement setups. The PCM is switched using $60\,$fs, $800\,$nm laser pulses.
    \textbf{D} Time resolved transmission during sequential amorphization of two spots within a crystalline matrix. The stepwise increase in transmitted amplitude reflects its exponential dependence on accumulated attenuation. Transmission stabilizes within approximately $250\,$ns, primarily limited by SAW propagation and reflections. The estimated upper limit for cooling after femtosecond optical excitation is approximately \SI{100}{ns} (Supplementary Fig.~S1). Inset: Optical micrograph identifying the switched regions within the PCM patch.
    \textbf{E} Transmission spectra of the fully crystalline and partially amorphous states generated in \textbf{D}.
    \textbf{F} Repeated switching and programming of intermediate transmission levels by partial recrystallization (spot size $\approx 200\,$\textmu m). Each crystallization step comprises approximately $1000$ low-fluence, $60\,$fs pulses; each amorphization step requires one high-fluence pulse.}
    \label{fig:1} 
\end{figure}

Surface acoustic waves (SAWs) propagating on piezoelectric substrates are accompanied by oscillating electric fields. Mobile charge carriers in a thin film deposited on the substrate can interact with these fields, affecting both the attenuation and propagation velocity of the acoustic waves through the acoustoelectric effect. Importantly, these two effects depend differently on the electrical conductivity of the film. Acoustic attenuation is strongest at intermediate conductivities, whereas the propagation velocity changes between the insulating and highly conducting limits. This distinction allows us to exploit the large conductivity contrast between the amorphous and crystalline states of PCMs to realize either dissipative amplitude modulation or low-loss phase modulation (Fig.~\ref{fig:1}A).

The dependence of SAW attenuation $\alpha$ and phase velocity $v$ on the sheet conductivity $\sigma_\square$ of the thin film is described by \cite{Wixforth1989}

\begin{equation} \label{eq:att_AE}
\alpha = k \frac{K_\text{eff}^2}{2} \frac{\sigma_\square/\sigma_\text{M}}{1+(\sigma_\square/\sigma_\text{M})^2},
\end{equation}

\noindent and

\begin{equation} \label{eq:velocity_AE}
\frac{\Delta v}{v_\text{c}} = \frac{v - v_\text{c}}{v_\text{c}} = \frac{K_\text{eff}^2}{2} \frac{1}{1+(\sigma_\square/\sigma_\text{M})^2},
\end{equation}

\noindent where $k$ is the SAW wavevector and $v_\text{c}$ is the propagation velocity for a perfectly conducting surface. Both effects scale with the effective electromechanical coupling coefficient $K_\text{eff}^2 = 2(v_0-v_\text{c})/v_\text{c}$, where $v_0$ denotes the velocity for a perfectly insulating surface. For the 128° YX LiNbO$_3$ substrate used in this work, literature values of $K_\text{eff}^2$ range from $0.053$ to $0.054$ \cite{Ciplys1998,Morgan2007}. In the following, we use $K_\text{eff}^2 = 0.053$. The characteristic sheet conductivity $\sigma_\text{M}$, at which acoustoelectric attenuation is maximal, is given by

\begin{equation}
\sigma_\text{M} = v_\text{c} (\epsilon_s + \epsilon_h),
\end{equation}

\noindent where $\epsilon_s$ and $\epsilon_h$ are the effective permittivities of the piezoelectric substrate and the half-space above the conducting film, respectively.

The strong electrical conductivity contrast of PCMs between amorphous and crystalline states allows these effects to be exploited using nanometer-thick films. Although changes in the mechanical (elastic) properties of PCMs have also been reported between crystalline and (as-deposited) amorphous states \cite{Nazeer2015,Ali2022}, the extent to which these contrasts can be accessed through reversible switching of PCM thin films remains less well established. Moreover, recent numerical investigations of mechanically mediated SAW control employ micrometer-thick PCM structures \cite{Najmi2026}, which poses additional challenges for reversible switching. We therefore focus on the electrical properties of two well-established PCMs, Ge$_2$Sb$_2$Te$_5$ and GeTe, whose conductivity contrasts allow access to different regimes of the acoustoelectric interaction (Fig.~\ref{fig:1}A). Ge$_2$Sb$_2$Te$_5$, widely explored in photonic applications due to its strong optical contrast and fast crystallization kinetics \cite{Rios2015,Feldmann2021,Yamada1987}, exhibits a pronounced attenuation contrast between its amorphous and crystalline states, enabling dissipative amplitude modulation. In contrast, GeTe, which is also employed in electronic RF switches due to its high crystalline-state conductivity \cite{El_Hinnawy2013}, provides a large change in SAW propagation velocity with comparatively little attenuation, making it suitable for low-loss phase modulation.

To demonstrate non-volatile attenuation control, we fabricated SAW delay lines on 128° YX LiNbO$_3$ ($f_\text{center}\approx 360\,\mathrm{MHz}$) incorporating a $30\,\mathrm{nm}$ thick, $500\,$\textmu m long, capped Ge$_2$Sb$_2$Te$_5$ film (Fig.~\ref{fig:1}C). SAWs are excited and detected using interdigital transducers (IDTs), while the PCM is reversibly switched between its amorphous and crystalline states using short laser pulses. Amorphization is achieved by melting and rapidly quenching selected regions with a single high-fluence $60\,\mathrm{fs}$ pulse, while recrystallization is induced by several thousand low-fluence pulses.

In its crystalline state, Ge$_2$Sb$_2$Te$_5$ strongly attenuates the SAW because its conductivity lies near the maximum of acoustoelectric attenuation (Fig.~\ref{fig:1}A). Amorphizing individual regions reduces this attenuation and increases the transmitted amplitude (Fig.~\ref{fig:1}D,E). Following each switching event, the transmission reaches its new steady-state level within about $250\,\mathrm{ns}$, limited by SAW propagation and multiple reflections within the PCM patch. Sequential amorphization increases transmission in discrete steps, and partial recrystallization enables intermediate transmission levels to be programmed (Fig.~\ref{fig:1}F). In all cases, the programmed transmission is retained without continuous control. The resulting attenuation contrast of $\approx 5\cdot10^{-2}\,\mathrm{dB}/\mu\mathrm{m}$ corresponds to an interaction length of only $200\,$\textmu m for $10\,\mathrm{dB}$ attenuation. Since acoustoelectric attenuation scales with frequency ($\alpha\propto k\propto f$, Eq.~\eqref{eq:att_AE}), even shorter interaction lengths are likely achievable at higher operating frequencies.

\begin{figure}[pt]
\centering
\includegraphics[width=1\textwidth]{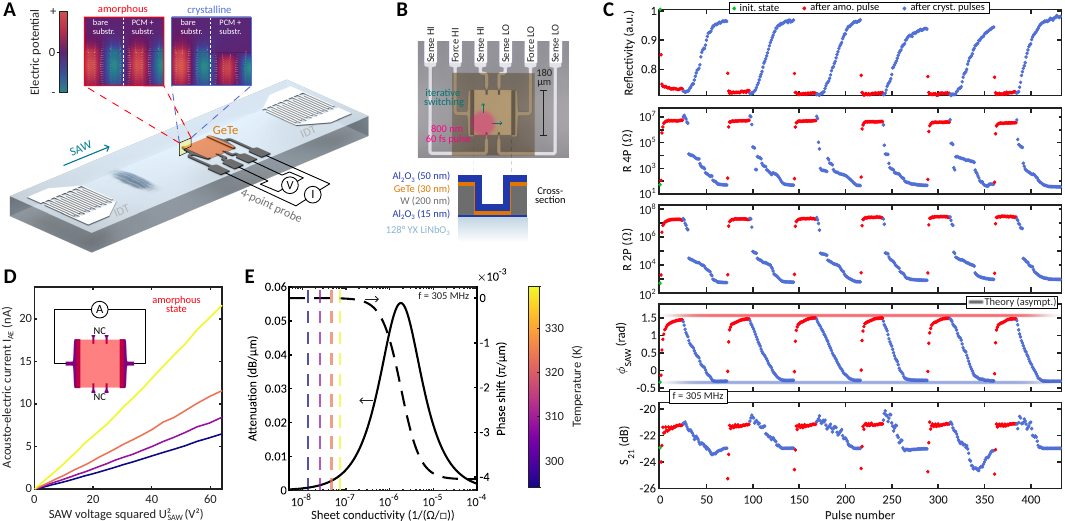}
\caption{\textbf{Non-volatile phase control using GeTe:}
    \textbf{A} Device for characterizing the acoustoelectric interaction of GeTe with SAWs using interdigital transducers (IDTs) and an integrated four-point probe. Inset: Simulated electric potential (2D finite-element simulations) showing field penetration in amorphous GeTe and screening in crystalline GeTe.
    \textbf{B} Top: Optical micrograph of the four-point probe device, switched by stitching individual laser spots. Bottom: Schematic cross section.
    \textbf{C} Optical reflectivity ($650\,$nm probe wavelength), electrical resistance (two- and four-point measurements), and acoustic transmission magnitude $S_{21}$ and phase $\phi_\text{SAW}$ (from scattering parameters) over several switching cycles. Amorphization requires one high-fluence $60\,$fs pulse per spot; crystallization requires several thousand low-fluence pulses. Theoretical phase values for both limiting states follow Eq.~\eqref{eq:velocity_AE}, with the initial phase (green) as reference. Intermediate resistances cannot directly predict acoustoelectric attenuation or phase velocity because they do not resolve the spatial distribution of amorphous and crystalline regions. Extended cycling is shown in Supplementary Fig.~S2.
    \textbf{D} Acoustoelectric current measured using the outer electrodes in amorphous GeTe scales with the squared excitation voltage $U_\text{SAW}^2$ and increases monotonically with temperature. $U_\text{SAW}$ is the peak-to-peak sinusoidal voltage applied to the transmitting IDT.
    \textbf{E} Acoustoelectric map showing how heating increases the sheet conductivity and, with that, the attenuation of amorphous GeTe, explaining the increasing current (\textbf{D}).}     
\label{fig:2} 
\end{figure}

Compared with dissipative amplitude modulation, low-loss phase modulation is more versatile. In addition to being used in direct phase-sensitive applications, such as phased arrays, phase modulators can also control the transmitted amplitude through constructive and destructive interference in Mach–Zehnder interferometers without relying on dissipation. We achieve low-loss phase modulation using GeTe, whose amorphous and crystalline states lie on opposite sides of the acoustoelectric attenuation peak (Fig.~\ref{fig:1}A). In the amorphous state, the sheet conductivity is sufficiently low for the electric field accompanying the SAW to penetrate the thin film. In the crystalline state, the field is almost completely screened (Fig.~\ref{fig:2}A). Switching between these states therefore produces a relative change in propagation velocity approaching $K_\text{eff}^2/2$, while acoustoelectric attenuation remains small in both states.

To demonstrate this effect, we fabricated a SAW delay line ($f_\text{center}\approx 300\,\mathrm{MHz}$) incorporating a capped, $30\,\mathrm{nm}$ thick GeTe film with an interaction length of $150\,\mu\mathrm{m}$ (Fig.~\ref{fig:2}A,B). An integrated four-point probe allows us to simultaneously track the electrical resistance of the film and its influence on SAW propagation. Repeated switching between amorphous and crystalline states reveals pronounced contrasts in optical reflectivity, electrical resistance, and acoustic phase (Fig.~\ref{fig:2}C). Whereas the optical reflectivity changes by approximately $30\,\%$, the electrical resistance changes by five orders of magnitude. This resistance contrast translates into a SAW phase contrast of approximately $0.55\,\pi$ ($3.7\cdot10^{-3}\,\pi/\mu\mathrm{m}$), in good agreement with the theoretical value for the insulating and conducting limits (Eq.~\eqref{eq:velocity_AE}). Importantly, the programmed phase shifts are again retained without continuous control, with a difference in transmission of only about $1\,\mathrm{dB}$ between the fully amorphous and crystalline states.

In contrast to the prediction for acoustoelectric attenuation (Fig.~\ref{fig:1}A), a slightly lower transmission in the crystalline state may arise from an acoustic impedance mismatch at the interfaces between the bare substrate and the conducting film. In intermediate states, the coexistence of amorphous and crystalline regions can introduce spatially varying phase shifts across the acoustic wavefront. The resulting interference at the receiving IDT may account for the observed variations in transmitted amplitude.

To further verify the acoustoelectric origin of the observed phase modulation, we measure the electric current induced by the propagating SAW in the GeTe film. This acoustoelectric current is expected to be proportional to both the SAW intensity and the acoustoelectric attenuation \cite{Weinreich1959,Rotter1998}. Using the outer electrodes of the four-point probe device (labeled ``Force HI/LOW'' in Fig.~\ref{fig:2}B) connected to an external low-impedance load, we investigate these dependencies in amorphous GeTe. Due to its semiconducting nature, heating amorphous GeTe increases its conductivity, moving it towards the maximum of the acoustoelectric attenuation curve (Fig.~\ref{fig:1}A). Consequently, both attenuation and the induced current are expected to increase. Consistent with these expectations, the measured acoustoelectric current scales with the squared SAW excitation voltage and increases monotonically with conductivity (Fig.~\ref{fig:2}D,E), supporting the proposed modulation mechanism.

Taken together, these results establish two complementary approaches to non-volatile SAW control: (1) dissipative amplitude modulation using Ge$_2$Sb$_2$Te$_5$ and (2) low-loss phase modulation using GeTe. The low-loss, persistent phase control enabled by GeTe allows for the creation of reconfigurable acoustic devices based on wave interference, as we will demonstrate next.

\FloatBarrier

\subsection*{Reconfigurable acoustic devices}

\begin{figure}[t]
    \centering
    \includegraphics[width=1\textwidth]{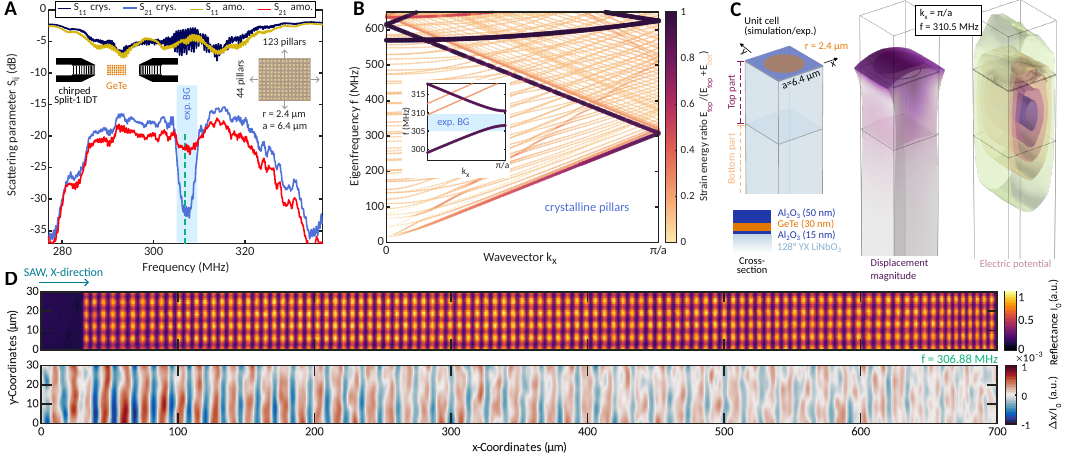}
    \caption{\textbf{Switchable acoustic reflector based on a two-dimensional GeTe phononic crystal:}
    \textbf{A} Measured scattering parameters for fully crystalline and fully amorphous configurations, showing approximately $10\,$dB transmission contrast within the phononic bandgap.
    \textbf{B} Band structure with crystalline GeTe pillars along the X-direction of the 128° YX LiNbO$_3$ substrate, calculated using three-dimensional finite-element simulations (see Methods). Color indicates the fraction of strain energy stored in the upper part of the simulation cell, allowing surface-localized modes to be identified \cite{Gao2023}. Inset: Magnified bandgap at the first Brillouin zone edge, in good agreement with experiment.
    \textbf{C} Left: Unit cell and layer stack used in simulations and experiments. Center and right: Simulated displacement magnitude and electric potential of a mode at the upper band edge, illustrating electric-field screening by crystalline GeTe.
    \textbf{D} Top: Optical reflectance map of a section of the crystalline phononic crystal. Bottom: SAW-induced surface tilt at $306.88\,$MHz (dotted line in \textbf{A}), measured using optical beam deflection (see Methods). Exponential decay within the bandgap is consistent with acoustic reflection. Supplementary Fig.~S3 shows the reflected signal in the time domain.}
    \label{fig:3}
\end{figure}

\begin{figure}[pt]
    \centering
    \includegraphics[scale=1]{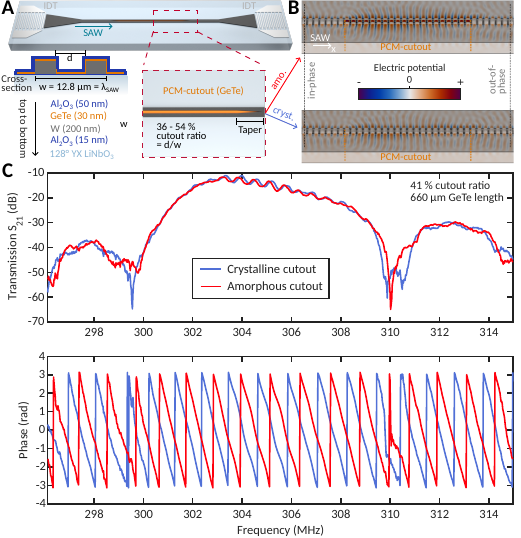}
    \caption{\textbf{Non-volatile phase control of guided SAWs using GeTe:} \textbf{A} Schematic illustration of the cutout waveguide design, enabling simultaneous acoustic confinement and phase modulation. Leakage and reflection losses are minimized by optimizing the cutout ratio $d/w$ (see Supplementary Fig.~S4) and tapering the PCM width. The cross section shows the layer stack and dimensions used in the fabricated devices and simulations. \textbf{B} Displacement magnitude (deformation) and electric potential (color) obtained from three-dimensional finite-element (FE) simulations of the cutout waveguide region ($d/w \approx 50\,\%$) with GeTe in its crystalline (top) and amorphous (bottom) states. Screening of the SAW electric field in the crystalline state and field penetration in the amorphous state give rise to a phase velocity contrast.
    \textbf{C} Transmission magnitude and phase of a fabricated waveguide device incorporating a $660\,$\textmu m long GeTe phase modulator with a cutout ratio of $d/w = 41\,\%$. Switching between the amorphous and crystalline states produces a phase shift of approximately $1.2\,\pi$ ($1.8\cdot10^{-3},\pi/$\textmu m) without a measurable change in transmission magnitude, demonstrating pure phase modulation of guided SAWs. The corresponding group delay difference of $\approx1.7\,$ns is estimated from the slope of the phase difference as a function of frequency.}
    \label{fig:4}
\end{figure}

First, we demonstrate a switchable reflector for freely propagating SAWs. Conventional acoustic reflectors typically rely on periodic structures that induce constructive interference of reflected waves within a specific frequency range \cite{Bell1976}. By introducing GeTe into such a structure, the reflection can be programmed through changes in the SAW propagation velocity. Rather than employing a conventional one-dimensional (1D) Bragg grating, we use a two-dimensional (2D) phononic crystal, as individual pillars can be switched more readily than extended gratings. The lattice parameter and pillar radius are chosen to give rise to a phononic bandgap around $300\,\mathrm{MHz}$ in the crystalline state of GeTe (Fig.~\ref{fig:3}A,B). Chirped interdigital transducers provide a broader excitation and detection bandwidth, allowing us to characterise the frequency-dependent response of the phononic crystal.

In the crystalline state, the GeTe pillars screen the electric field accompanying the SAW (Fig.~\ref{fig:3}C), introducing an acoustic impedance mismatch at each pillar interface. The resulting partial reflections interfere constructively within a specific frequency range, which gives rise to a phononic bandgap. Three-dimensional (3D) finite-element (FE) simulations predict a bandgap centered around $307\,\mathrm{MHz}$ along the propagation direction (X-axis of the 128° YX LiNbO$_3$ substrate, Fig.~\ref{fig:3}B). In agreement with these simulations, the measured SAW transmission decreases by approximately $15\,\mathrm{dB}$ within the bandgap relative to the band edges (Fig.~\ref{fig:3}A). In this frequency range, propagating modes are prohibited, resulting in an exponentially decaying acoustic amplitude inside the phononic crystal, as experimentally verified by spatially mapping the SAW-induced surface tilt (Fig.~\ref{fig:3}D).

Switching the GeTe pillars to the amorphous state reduces the acoustic velocity contrast between the pillars and the surrounding substrate, which suppresses the bandgap (Fig.~\ref{fig:3}A). The overall transmission decreases slightly ($\approx 2\,\mathrm{dB}$), consistent with the higher acoustoelectric attenuation of amorphous GeTe (Fig.~\ref{fig:1}A). This additional attenuation could be reduced by decreasing the GeTe film thickness while maintaining a large propagation velocity contrast (Fig.~\ref{fig:1}A). A weak residual transmission dip remains within the original frequency range of the bandgap, which may arise from the mechanical loading of the substrate by the GeTe pillars. The resulting transmission contrast between the amorphous and crystalline configurations of approximately $10\,\mathrm{dB}$ at $307\,\mathrm{MHz}$ demonstrates a non-volatile switchable acoustic reflector.

While the devices demonstrated so far operate with freely propagating SAWs, acoustic waveguides enable the realization of integrated phononic circuits with functionalities analogous to those established in integrated photonic circuits \cite{Xu2025}. In order to extend non-volatile phase control to guided SAWs, we incorporate GeTe into tungsten-based acoustic waveguides.

The waveguides are $200\,\mathrm{nm}$ thick and $12.8\,$\textmu m wide  tungsten strips that locally reduce the SAW phase velocity through both electric field screening and mechanical loading, which confines and guides the acoustic wave \cite{Yamagata2023}. The electrical screening also prevents acoustoelectric interaction with a PCM film deposited on top of the waveguide. We therefore introduce a longitudinal cutout in the center of the tungsten strip, in which the GeTe film is placed (Fig.~\ref{fig:4}A). This geometry introduces a trade-off between acoustic confinement and modulation strength. Increasing the cutout width enhances the interaction between the SAW and the PCM but weakens acoustic confinement, which can introduce leakage losses. At the same time, a narrow cutout limits the achievable phase shift. Finite element simulations suggest a cutout ratio $d/w$ (cutout width relative to the waveguide width) of about $50\,\%$ as a good compromise between acoustic confinement and modulation strength (Fig.~\ref{fig:4}B and Supplementary Fig. S4).

Figure~\ref{fig:4}c shows the transmission through a waveguide with cutout ($d/w\approx 41\,\%$) incorporating a $660\,$\textmu m long GeTe phase modulator. Switching between the fully amorphous and crystalline states produces a phase shift of approximately $1.2\,\pi$ ($1.8\cdot10^{-3}\,\pi/$\textmu m) at the center frequency of $305\,\mathrm{MHz}$, without a significant change in transmitted amplitude. This demonstrates pure phase modulation of guided SAWs (see Supplementary Fig. S5 for a comparison of different cutout ratios).

\begin{figure}[t] 
\centering
\includegraphics[width=\textwidth]{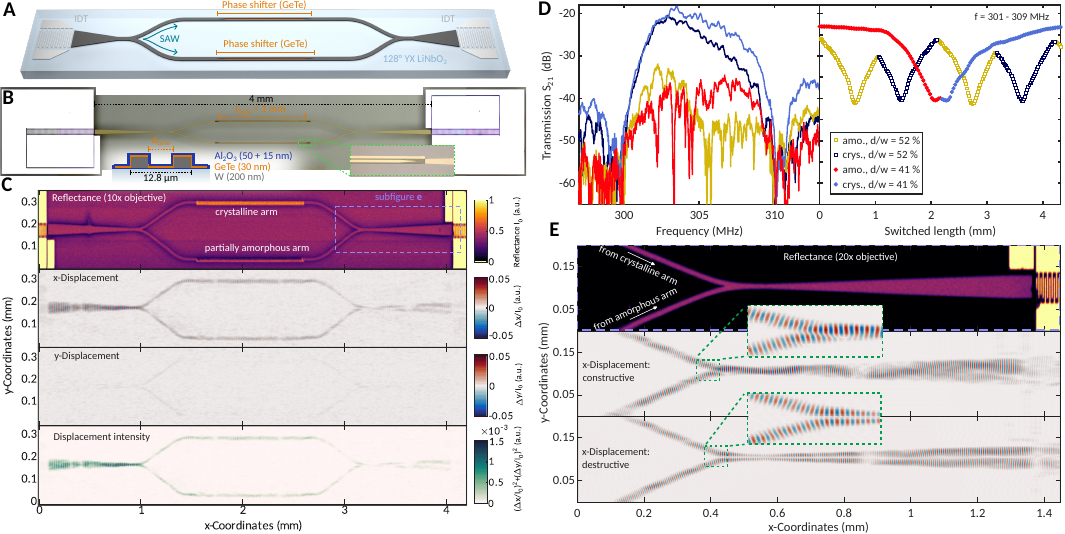}
\caption{\textbf{Non-volatile Mach–Zehnder interferometer:}
\textbf{A} Schematic of the interferometer incorporating a GeTe waveguide phase modulator (Fig.~\ref{fig:4}) for balancing potential losses.
\textbf{B} Optical micrograph of the fabricated device and schematic cross section of the modulators.
\textbf{C} Top: Optical reflectance map. Below: Spatially resolved SAW-induced relative surface tilt along the x- and y-directions and corresponding relative acoustic intensity distribution in a low-transmission state with one arm partially amorphized. Surface tilt is measured using optical beam deflection (see Methods).
\textbf{D} Left: Electrical transmission magnitude of two interferometers with cutout ratios of $41\,\%$ and $52\,\%$ in their low- (red and yellow) and high-transmission (light and dark blue) states across the passband. Right: Electrical transmission at selected frequencies versus amorphized or recrystallized modulator length, demonstrating continuous programmability over at least $15\,$dB (see Supplementary Fig.~S6).
\textbf{E} Top: Optical reflectance map of the second Y-splitter. Center: SAW-induced surface tilt in the high-transmission state, where the waves recombine in phase and excite the fundamental waveguide mode. Bottom: SAW-induced surface tilt in the low-transmission state, where a relative phase shift of approximately $\pi$ excites a second-order mode. Its antisymmetric electric potential causes destructive interference at the receiving IDT, suppressing electrical transmission rather than acoustic propagation.}     
\label{fig:5} 
\end{figure}

We realize non-volatile control of electrical transmission through acoustic wave interference by combining two of these waveguide phase modulators in a Mach–Zehnder interferometer (MZI) (Fig.~\ref{fig:5}A,B). Partial amorphization of one interferometer arm reduces the transmitted power by approximately $15$--$20\,\mathrm{dB}$ across the passband, with extinction ratios of up to $40\,\mathrm{dB}$ at individual resonances (Fig.~\ref{fig:5}D). Furthermore, varying the amorphized length enables the continuous programming of intermediate transmission levels (Fig.~\ref{fig:5}D).

Spatially resolved measurements of the displacement field reveal the mechanism underlying this transmission contrast. In the high transmission state, the waves from the two interferometer arms recombine in phase at the second Y-splitter, exciting the fundamental waveguide mode, which propagates through the taper towards the receiving transducer (Fig.~\ref{fig:5}E, center panel). In the low transmission state, a relative phase shift of approximately $\pi$ instead leads to the excitation of a second-order mode with a node at the center of the waveguide (Fig.~\ref{fig:5}C and Fig.~\ref{fig:5}E, lower panel). Rather than canceling upon recombination, the two waves therefore continue to propagate as a higher-order mode. Since the associated electric potential averages to zero across each finger of the receiving IDT, this mode couples only weakly to the electrical output. The observed electrical transmission contrast thus arises from acoustic mode conversion and subsequent destructive interference at the receiving IDT, rather than the destructive interference of the acoustic waves upon recombination. In this sense, the interferometer acts as a non-volatile, programmable acoustic mode converter.

Together, these devices demonstrate how persistent control of the local SAW propagation velocity enables reflection, phase modulation and interference to be programmed in both freely propagating and guided acoustic waves.


\FloatBarrier
\subsection*{Conclusion}

We have demonstrated compact, non-volatile control of the amplitude and phase of SAWs by exploiting the acoustoelectric interaction between propagating waves and thin films of PCMs. The contrasting conductivities of Ge$_2$Sb$_2$Te$_5$ and GeTe allow for dissipative amplitude modulation and low-loss phase modulation, respectively. Building on the low-loss phase control enabled by GeTe, we realize switchable phononic bandgaps, guided-wave phase modulators, and Mach–Zehnder interferometers with continuously programmable electrical transmission. In all these devices, the programmed acoustic response is encoded in the material state and retained without sustained external control.

The ability to program acoustic reflection offers opportunities to reconfigure RF filters, delay lines, resonant cavities, and signal routing in multi-port SAW devices. Extending non-volatile phase control to guided SAWs provides a route towards reconfigurable integrated phononic circuits. In particular, Mach–Zehnder interferometers constitute fundamental building blocks for implementing linear transformations in wave-based circuits \cite{Clements2016}. Eliminating the need for continuous control power makes our approach particularly attractive for acoustic circuits that require infrequent updates of a programmed configuration.

The integration of functional materials, including semiconductors, two-dimensional materials, and superconductors, has expanded the capabilities of piezoelectric acoustic devices \cite{Coldren1971,Preciado2015,Lienhart2023,Hackett2023}. Our work adds persistent and rewritable control to this platform. By encoding the acoustic response directly in the material state, we extend the non-volatile programmability of PCMs from electronic and photonic devices to acoustic circuits, laying the foundation for field-programmable, all-acoustic radio-frequency signal processing.

\FloatBarrier

\clearpage 
\linespread{1} 
%
\bibliography{sn-bibliography} 
\bibliographystyle{sciencemag}

\section*{Acknowledgments}
\paragraph*{Funding:}
We acknowledge support from the German Research Foundation (DFG) through the collaborative research centres Nanoswitches (CRC 917) and Intelligent Matter (SFB 1459/2 2025 – 43368249) as well as the European Research Council (ERC-Grant 640003).
\paragraph*{Author contributions:}
M.S. and H.J.K. conceived the study. J.B. and S.W. conceived and performed all experiments and simulations and analyzed the data. J.B. designed and fabricated the experimental devices. M.W. and N.V. performed preliminary experiments. All authors contributed to the interpretation and compilation of the results in a series of discussions
in the course of this study. J.B. wrote the manuscript with input from all
authors. M.S. supervised the project. M.S. and H.J.K. provided resources.
\paragraph*{Competing interests:}
The University of Münster has filed a patent application based on an invention made by the authors which is closely related to the findings described in this manuscript. The patent application is currently pending at the German Patent and Trade Mark Office (DPMA)

\paragraph*{Data, code and materials availability:}
All data needed to evaluate the conclusions in the paper are present in the paper and/or the Supplementary Text. The data will be made publicly available in a suitable repository upon publication.

\newpage

\renewcommand{\thefigure}{S\arabic{figure}}
\renewcommand{\thetable}{S\arabic{table}}
\renewcommand{\theequation}{S\arabic{equation}}
\renewcommand{\thepage}{S\arabic{page}}
\setcounter{figure}{0}
\setcounter{table}{0}
\setcounter{equation}{0}
\setcounter{page}{1} 

\begin{center}
\section*{Supplementary Materials for\\ \scititle}

	Joel~Billermann$^{\ast\dagger}$,
	Sebastian~Walfort$^{\dagger}$,
	Matthias~Weiß$^{}$,
    Niklas~Vollmar$^{}$, \\
    Hubert~J.~Krenner$^{\ast}$,
    Martin~Salinga$^{\ast}$\\
	\small$^\ast$Corresponding author. Email: joel.billermann@uni-muenster.de,\and
    \small krenner@uni-muenster.de,
    martin.salinga@uni-muenster.de\\
	\small$^\dagger$These authors contributed equally to this work.
\end{center}

\subsubsection*{This PDF file includes:}
Materials and Methods\\
Supplementary Text\\
Figures S1 to S6\\
Tables S1 to S2\\
References \textit{(50-\arabic{enumiv})}\\ 

\subsection*{Materials and Methods}

\subsubsection*{Sample fabrication} \label{sec:fab}
Ge$_2$Sb$_2$Te$_5$-based samples (non-volatile attenuation contrast) were fabricated on 128° YX LiNbO$_3$. First, the samples were cleaned in acetone and IPA in an ultrasonic cleaner and further cleaned in an O$_2$ plasma asher. For these samples, a mask-based photolithography approach was chosen. Negative AZ nLOF 2020 photoresist was used for all fabrication steps and spin-coated at a thickness of about $1.7\,$\textmu m at a rotation speed of $4000\,$rpm for $90\,$s after a pre-bake at $110\,$°C for $30\,$min to remove water residues. After a soft-bake at $100\,$°C for $120\,$s, photoexposure was performed using an EVG620 NT mask aligner in soft contact mode at a dose of about $62\,$mJ/cm$^2$ (i-line). Developing the exposed structures involved a post-exposure bake at a temperature of $110\,$°C for $60\,$s and the main development step in AZ 726 MIF photoresist developer for about $70$-$90\,$s, depending on the structure sizes. Development was performed with manual agitation and the reaction was stopped in DI water. For all fabricated structures, lift-off patterning was chosen, where either TechniStrip NI555 photoresist remover (room temperature or $60\,$°C) or acetone (room temperature) was used to remove the resist. Using these methods, in a first step, $80\,$nm Au ($5\,$nm Cr adhesion layer) IDTs were fabricated by means of e-beam physical vapor deposition, followed by the Ge$_2$Sb$_2$Te$_5$ patch, which consists of (bottom to top) $10\,$nm Al$_2$O$_3$ (diffusion barrier), $30\,$nm Ge$_2$Sb$_2$Te$_5$ and $5\,\text{nm}+12.5\,$nm Al$_2$O$_3$ (capping). The lower oxide layer and lower part of the capping oxide were deposited by means of RF magnetron sputter deposition in a von Ardenne LS 730S sputtering system using a $4\,"$ Al$_2$O$_3$ target at a forward power of $80\,$W and an argon flow of $40\,$sccm at $6 \cdot 10^{-3}\,$mbar and a base pressure of about $1 \cdot 10^{-6}\,$mbar. The Ge$_2$Sb$_2$Te$_5$ was sputtered in the same device, but using a DC $6\,"$ magnetron target at a power of $20\,$W and the same Ar gas settings. These three steps were performed without breaking the vacuum to reduce the risk of oxidation. The upper part of the capping oxide was deposited by means of atomic layer deposition (ALD) at a deposition temperature of $100\,$°C using a trimethylaluminum precursor and H$_2$O as an oxygen source in a Cambridge NanoTech Savannah device. The ALD Al$_2$O$_3$ overlaps the edges of the PCM, which is achieved through an additional lithography step. This further reduces the risk of oxidation and increases mechanical stability for the switching process. 

For the GeTe-based samples, a slightly different fabrication approach was chosen. In case no details are stated, the same parameters as described above were used. The cleaning process is the same as that described for the Ge$_2$Sb$_2$Te$_5$-based samples. Photolithography was performed by using a Microlight3D Smart Print UV maskless lithography instrument, operating at $385\,$nm. AZ MiR 701 positive photoresist was used at a thickness of about $700\,$nm, which was spin-coated at $3000\,$rpm for $30\,$s and soft-baked at $90\,$°C for $60\,$s. The resist was exposed using a $10\,$x objective lens, an exposure time of $0.165\,$s and a UV power of $50\,\%$ (no power specified by manufacturer). This is followed by a post-exposure bake at $110\,$°C for $60\,$s and the development in AZ 726 MIF (manual agitation) for $30\,$s, which is stopped in DI water. Except for the tungsten structures, all fabrication steps were performed by lift-off patterning. The tungsten structures were patterned using a reactive ion etching (RIE) approach in an Oxford PlasmaPro 100 RIE device using SF$_6$ process gas at $50\,$sccm flow, $30\,$W HF and $200\,$W ICP power at a table temperature of $20\,$°C. Besides the deposition processes already described above, GeTe, tungsten and aluminum deposition were performed in the same magnetron sputter deposition device using $6\,"$ DC magnetron targets at a power of $30\,$W, $100\,$W and $150\,$W, respectively. An Ar pressure of $6 \cdot 10^{-3}\,$mbar at a flow of $40\,$sccm - $50\,$sccm was used. Using these process parameters, first, an unstructured $15\,$nm ALD Al$_2$O$_3$ layer, which acts as a diffusion barrier and improves adhesion of the following layers, was deposited. Second, the $200\,$nm tungsten structures were patterned by first depositing the film, followed by reactive ion etching at the above described parameters for $70\,$s. As a next step, the $30\,$nm GeTe layer is deposited, followed by a $1.35\,$nm Al$_2$O$_3$ in-situ capping. Third, a $50\,$nm ALD Al$_2$O$_3$ capping was deposited, either on the entire chip (waveguide devices) or locally on the PCM patch (four-point probe devices, electrical contact to tungsten probes necessary). As a last step, the IDTs were patterned in $80\,$nm aluminum. To facilitate the wire-bonding process of the four-point probe devices, aluminum was also used as a contact pad material.

To improve the adhesion prior to the deposition in lift-off processes, O$_2$ plasma ashing was used to remove residual resist.

All heating steps require slow heating and cooling rates (max. $5$-$10\,$K/min) to reduce the risk of damage to the substrate and/or to already fabricated structures. For sensitive structures, such as the four-point probes or the tungsten waveguides, a $100\,$nm metal (tungsten) layer was deposited on the backside of the substrate to reduce the risk of electrostatic discharge. 

\subsubsection*{Optical switching}
To switch PCM patches, having lateral extents of up to $1000\,$\textmu m in one dimension, between amorphous and crystalline states, the samples were installed in a motorized $xyz$ stage to allow for stepwise (stitched) switching. In this setup, a $60\,$fs $800\,$nm laser (Coherent Astrella) was focused onto the sample using a 10x objective lens or a comparable lens system. To increase the spot size, reducing the number of required switching steps, the laser beam was slightly defocused on the sample surface by using an additional long-focal-length lens in the beam path. For the amorphization, single high energy pulses were used. For the crystallization, several 1000's of low-fluence pulses were used to iteratively recrystallize the amorphous volume. 

\subsubsection*{Electrical setup}
For the electrical characterization of the fabricated devices, either an analysis in the frequency domain or in the time domain was chosen. For the steady-state frequency domain analysis, a Rohde \& Schwarz ZNL6 vector network analyzer was used to determine the scattering parameters of the devices. For time-resolved measurements, an Agilent 81160A signal generator is used in combination with a Tektronix DPO72304DX $23\,$GHz fast oscilloscope. This way, time-resolved SAW transmission during amorphization was measured, where the envelope of the transmitted signal at the SAW frequency was resolved by means of a continuous wavelet transformation (CWT). The same pulse generator was used for the phase-locked surface tilt measurements (see below), where the SAW pulse was triggered by the fs laser in order to synchronize excitation and detection of the wave. For these measurements, single fs laser pulses needed to be resolved, which was realized by measuring the response of a photodiode using a data acquisition card triggered by the laser. Resistance and current measurements, e.g. the acoustoelectric current, were measured with a Keithley 2450 source measure unit.

\subsubsection*{Surface tilt measurement}

To resolve the SAW amplitude spatially, the SAW-induced surface tilt was measured. A laser beam that is reflected from a tilted surface is slightly deflected, which can be resolved by converting the deflection into an amplitude modulation through the knife-edge technique \cite{Monchalin1986}. To allow for two-dimensional displacement resolution, we used a four-quadrant photodiode, which detects shifts in a focused laser spot, instead of a knife-edge. By synchronizing the excitation of the SAW (signal generator) to the pulsed $60\,$fs laser, we are able to resolve the SAW-induced surface tilt at a certain point in time after excitation of the SAW. In contrast to methods that use CW lasers, our measurement technique is not limited to standing waves. The SAW is spatially resolved by mounting the samples in a motorized $xyz$ stage, which was moved continuously in $x$-direction while measuring the deflection of the individual pulses using the four-quadrant photodiode, i.e. the $xy$-image is constructed linewise. Continuous motion was employed to reduce the measurement time.

To reduce noise, several average iterations of each line-scan were recorded and aligned (removing drift) before being averaged. The averaged scans were then masked to reduce the influence of scattering at the edges of thin films, a 1D CWT filtering was performed and finally, smoothing was performed using a Gaussian kernel. CWT filtering involves decomposing the image into its (spatial) frequency components, bandpass-filtering and transforming the remaining frequency components back into the spatial domain. In our case, we removed frequency components outside of a defined interval centered at the SAW wavelength. Since the filtering was performed in one dimension (linewise in $x$-direction), the effective wavelength (projected onto $x$) is longer in case the wave exhibits a $k_y$-component. Thus, the interval needs to be chosen large enough to also include these wave components.

\subsubsection*{Simulations}
All simulation were performed using COMSOL Multiphysics, a finite element analyzer and solver. Piezoelectricity was included by coupling the Solid Mechanics module with the Electrostatics module. For the simulation of the phononic band structure and waveguided modes an eigenmode analysis was performed, whereas a frequency domain study is carried out for the characterization of laterally extended devices, that cannot be reduced to a simple unit cell. Important material properties used for the simulations can be found in the Supplementary text.

\subsection*{Supplementary Text}

\subsubsection*{Existing approaches to surface acoustic wave modulation}

Several mechanisms have been demonstrated for controlling the amplitude and phase of surface acoustic waves (SAWs) using electrical, magnetic or thermal fields. While these approaches differ in terms of their underlying physical interactions, they generally require sustained external control to maintain a programmed acoustic response.

Electroacoustic modulation makes use of the changes in the elastic properties of a piezoelectric substrate or waveguide induced by an electric field. These devices allow for rapid modulation and control at the single-phonon level at millikelvin temperatures. However, reported implementations require relatively high voltages ($\geq 50\,\mathrm{V}$) and large device dimensions ($\approx 1\,\mathrm{cm}$ at $2.5\,\mathrm{GHz}$ for a phase shift of $\pi$) \cite{Shao2022}.

Magnetoelastic coupling is another mechanism that can be used to tune SAW propagation in a volatile manner \cite{Yang2021,Puebla2022}. For example, a TbFe$_2$–LiNbO$_3$ delay line exhibited a relative SAW velocity change of $-0.27\,\%$ at $42\,\mathrm{MHz}$ under an external magnetic field of approximately $0.4\,\mathrm{T}$ \cite{Yamaguchi1980}. 

Acoustoelectric modulation enables control of SAW propagation by changing the electrical conductivity of a material interacting with the wave. For example, the attenuation of SAWs can be tuned by varying the carrier density in a semiconducting thin film through an applied gate voltage \cite{Parmenter1953,Rotter1998}. Compared with electroacoustic implementations, this approach has been demonstrated with considerably smaller device dimensions ($\approx 700\,$\textmu m) and lower control voltages ($\approx 10\,\mathrm{V}$ at $344\,\mathrm{MHz}$). However, in implementations that tune the carrier density through a gate voltage, the modified acoustic response is retained only while the corresponding voltage is applied.

Temperature-dependent material properties provide additional routes to SAW modulation. The temperature-driven metal–insulator transition in V$_2$O$_3$ has been exploited to modulate both SAW attenuation and propagation velocity \cite{Mueller2005}. However, the modified response requires maintaining the corresponding temperature and is reversed when the temperature change is reversed. Alternatively, thermoacoustic modulation relies on temperature-induced changes in the propagation velocity of the substrate or waveguide. Such approaches can require substantial heating power, with reported values of approximately $0.8\,\mathrm{W}$ at $1.5\,\mathrm{GHz}$ for a device length of $100\,$\textmu m and a phase shift of $\pi$ \cite{Xu2025_2,Xu2025}.

More recently, Zhang et al. integrated an Ag/SiO$_2$/Au memristor with a ZnO-based acoustoelectric phase shifter to realize electronically programmable SAW phase modulation \cite{Zhang2026}. The memristor acts as a non-volatile electrical access device. However, the acoustic phase modulation remains voltage-dependent, with a reported phase shift of approximately $187^\circ$ at an applied bias of $25\,\mathrm{V}$ and mA currents. In their demonstrated neural network, a continuous bias voltage of $17\,\mathrm{V}$ is required to obtain a phase difference of $\pi/2$ between the programmed states. Thus, although the electrical control state is retained non-volatilely, maintaining the corresponding acoustic phase contrast requires an external bias voltage and current.

While these approaches offer a versatile way to control SAW propagation, the demonstrated implementations generally require continuous electrical, magnetic, or thermal control to maintain the desired acoustic response. This distinguishes them from non-volatile modulation, in which the programmed state is retained even after the external programming stimulus has been removed.

\subsubsection*{Estimating the cooling time after femtosecond laser pulse excitation}

We performed finite element simulations in Comsol Multiphysics (Transient Electromagnetic (ewt) together with the Heat Transfer (ht) module) to estimate the cooling time following optical excitation with a $60$ femtosecond (fs) laser pulse. The goal is to give an upper bound for the timescale where thermal transients can influence the time-resolved signal in Fig. 1D of the main text.
Figure S1a shows the two-dimensional simulated structure during optical excitation with a \SI{60}{fs}, \SI{800}{nm} laser pulse at $t=\SI{130}{fs}$. The simulation uses periodic boundary conditions on the sides, so there is no lateral heat flow which increases the cooling rate in the experiment. The layer stack (inset of Fig. S1a) is the same as in the experiment. The model includes thermal interface resistances: For the Ge$_2$Sb$_2$Te$_5$-Al$_2$O$_3$ interface we use the value for Ge$_2$Sb$_2$Te$_5$-ZnS:SiO$_2$ from literature $R_\text{th}=\SI{2e-8}{\kelvin\square\meter\per\watt}$\cite{Kim2000}. For the LiNbO$_3$- amorphous Al$_2$O$_3$ interface we use the value for the sapphire-amorphous Al$_2$O$_3$ interface $R_\text{th}=\SI{2.2e-8}{\kelvin\square\meter\per\watt}$ \cite{Paterson2020}. The optical and thermal material properties are listed below.

\renewcommand{\arraystretch}{1.0} 
\begin{table}[ht]
    \centering
    \caption{Material properties: All parameters are simulated as temperature independent. A temperature depended thermal conductivity of the amorphous films (Ge$_2$Sb$_2$Te$_5$, Al$_2$O$_3$) or thermal interface resistances would increase the cooling rate.}
     \label{tab:therm_pro}
    \begin{tabular}{|c|c|c|c|c|c|} 
    \hline
    Material & $n$ & $\rho\,[\SI{}{\kg\per\m\cubed}]$ & $c_p\,[\SI{}{\J\per\kg\per\K}]$ & $\kappa\,[\SI{}{\watt\per\m\per\K}]$ & $H_m\,[\SI{}{\kJ\per\kg}]$  \\ 
    \hline \hline
     Al$_2$O$_3$ & 1.7  & 3000 & 800 & 2 & - \\
     \hline
    Ge$_2$Sb$_2$Te$_5$ & 4.5+i2.5& 6250  & 210 & 0.2  & 130 \\
    \hline
    LiNbO$_3$ & 2.3  & 4640 & 650 & 4.5 & -  \\
    \hline
    \end{tabular} 
\end{table}
\renewcommand{\arraystretch}{1}

\noindent The heating process is simplified in the sense that electron and lattice temperature are assumed to be in equilibrium at all times. In reality, the \SI{800}{nm} pulse excites the electron system of Ge$_2$Sb$_2$Te$_5$, which then transfers heat to the lattice with an about \SI{3}{ps} time constant \cite{Zalden2019}. This should not affect the cooling rate on much longer (nanosecond) timescales.

The simulations shows that the Ge$_2$Sb$_2$Te$_5$ (GST) film quenches to below its glass transition temperature (around \SI{400}{K}) within \SI{10}{ns}. The residual heat is then removed within hundreds of nanoseconds. We thus do not expect any thermal transients in the measured SAW signals after a microsecond.

\begin{figure}[ht]
    \centering
    \includegraphics[width=\textwidth]{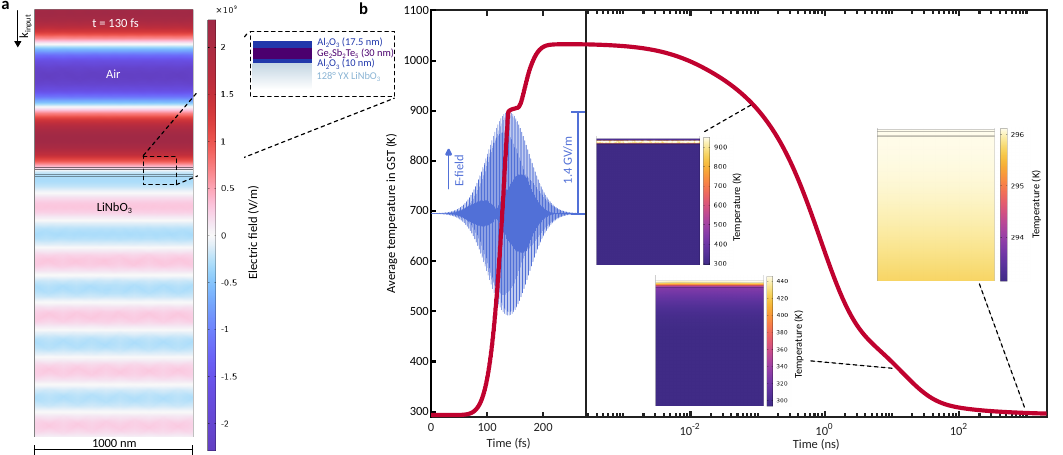}
    \caption{\textbf{Switching simulation: a} Electric field distribution at $t=\SI{130}{fs}$ during excitation with a \SI{60}{fs}, \SI{800}{nm} laser pulse. The simulation uses periodic boundary condition on the sides and a scattering boundary condition at the bottom of a \SI{5}{\micro\meter} thick substrate. \textbf{b} Average temperature of the Ge$_2$Sb$_2$Te$_5$ (GST) film during heating on femtosecond timescales (together with the applied electric field at the top air interface) followed by cooling on nanosecond timescales (together with the 2D temperature distribution at certain points in time). The bottom of the substrate is fixed at \SI{293.15}{K} while the sides of the simulation domain use periodic boundary conditions.}
    \label{fig:S1} 
\end{figure}
\FloatBarrier

\subsubsection*{Extended cycling of GeTe phase modulator}

\begin{figure}[h]
    \centering
    \includegraphics[scale=1]{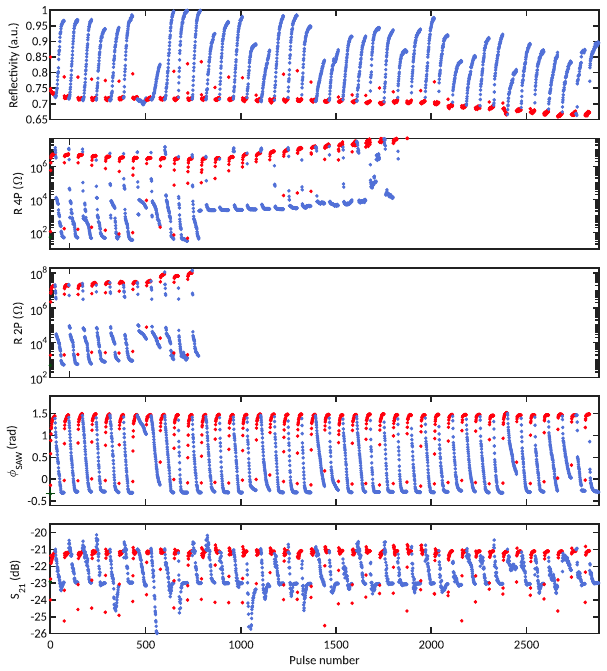}
    \caption{\textbf{Optical cycling of GeTe SAW phase modulator:} Repeated amorphization and recrystallization of a GeTe patch in an on-chip four-point setup. Amorphization is achieved by employing single high-fluence $60\,$fs $800\,$nm laser pulses, while several 1000's of low-fluence pulses are used for the crystallization. In case no resistance data point is shown, an open circuit is measured.}
    \label{fig:S2} 
\end{figure}

The same GeTe four-point probe device shown in the main text was cycled for approximately $40$ cycles, which is shown in Fig.~\ref{fig:S2}. While the optical degradation sets in after about $30$ cycles, the SAW phase still shows no degradation. This clearly demonstrates the ability of the SAW to probe the entire PCM patch, reducing the influence of local damage on the modulator output. The electrical measurements show an increase in resistance after about $6$ cycles, which is caused by the PCM being ablated from the tungsten electrodes due to the repeated melting and recrystallization. This creates a weak point in the device, from which the PCM patch is ablated over the switching cycles. Stability could be improved by placing the PCM below the tungsten electrode. While our ability to measure the electrical properties of the PCM quickly degraded, the electrical properties themselves were still intact and capable of modulating the SAW phase throughout the full sequence of experiments without any sign of degradation.

\FloatBarrier
\subsubsection*{SAW reflection at 2D phononic crystal}

To demonstrate that the exponentially decreasing SAW amplitude in the fully crystalline 2D phononic crystal within the bandgap (Fig.~3d in the main text) is indeed caused by the wave being reflected, the scattering parameter at the input port (IDT) $S_{11}$ are investigated.

\begin{figure}[h]
    \centering
    \includegraphics[scale=1]{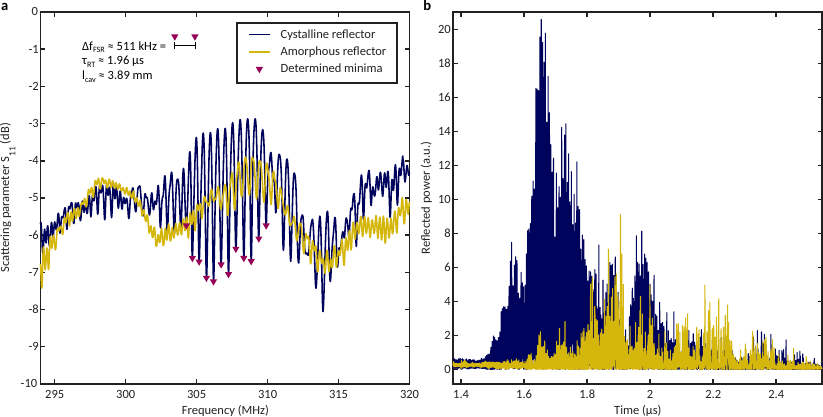}
    \caption{\textbf{Reflection of the SAW at the phononic crystal:} \textbf{a} Scattering parameter $S_11$, i.e. the reflection of the electrical signal at port 1 (IDT). In the crystalline state of the reflector, a resonance pattern can be seen, whose free spectral range corresponds to the center-center distance between the IDT and the phononic crystal/reflector. This confirms the phononic crystal to act as a switchable reflector when the PCM pillars are switched to crystalline states. In contrast, the fully amorphous state does only show a weak resonance pattern. \textbf{b} Time-domain response function at port 1, which is reconstructed by calculating the inverse Fast Fourier transform (IFFT) of the scattering parameters shown in \textbf{a}. An increase in reflected power for the crystalline device state is also seen here.}
    \label{fig:2d_refl} 
\end{figure}

As shown in Fig.~\ref{fig:2d_refl}a, a resonance pattern can be seen in the $S_{11}$ parameter for the fully crystalline device. The mean free spectral range $\Delta f_\text{FSR}$ of those resonances corresponds to a round trip time $\tau_\text{RT} = 1/\Delta f_\text{FSR} \approx 1.96\,$\textmu s, which is also seen in the time-resolved reflection in Fig.~\ref{fig:2d_refl}b. Using the free surface SAW phase velocity $v_0 = 3979\,$m/s \cite{Morgan2007} in 128° YX LiNbO$_3$, we obtain a cavity length $l_\text{cav} \approx 3.89 \,$mm, approximately corresponding to the center-center distance of the excited IDT and the phononic crystal. Furthermore, the time-domain response function (Fig.~\ref{fig:2d_refl}b) demonstrates the increased reflection power in the crystalline device state. Thus, the exponentially decaying SAW amplitude is indeed caused by the SAW being reflected at the phononic crystal.

\FloatBarrier
\subsubsection*{Loss and group velocity in waveguided GeTe modulators}

\paragraph*{Cutout ratio optimization via finite element simulations}

\begin{figure}[h]
    \centering
    \includegraphics[scale=1]{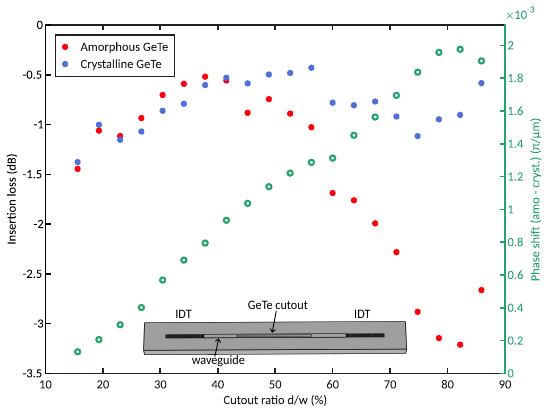}
    \caption{\textbf{Simulated insertion loss and phase shift in waveguided GeTe phase modulator:} The simulated device consists of a $1200\,$\textmu m long tungsten waveguide ($200\,$nm thickness) and a $250\,$\textmu m long PCM cutout. Insertion loss was determined by comparing the cutout waveguide to a reference waveguide without cutout. The simulated structure included IDTs, waveguide tapers in front of both IDTs and the waveguide itself, as shown in the sketch of the simulation cell. Lengths in propagation direction of the shown cell are not to scale. The values used for the amorphous and crystalline conductivity are stated below in the section "Material properties used in finite element simulations".}
    \label{fig:S4} 
\end{figure}

To determine the ideal cutout ratio, frequency domain simulations were performed in COMSOL Multiphysics. Insertion loss and phase shift between fully amorphous and crystalline devices as a function of cutout ratio was determined (Fig.~\ref{fig:S4}).

Although the phase contrast increases further when the cutout ratio exceeds $50\,\%$, the loss in the amorphous state begins to diverge from that in the crystalline state, trending toward higher losses. This is due to a reduced wave confinement in the amorphous states, caused by the lower effective acoustic refractive index due to the reduced width of the waveguide material (here tungsten). This causes losses due to leakage of the wave. Since a changing loss between the amorphous and crystalline state is not desirable (unbalanced amplitude in interferometer applications), optimal cutout ratios are found to be located around $d/w = 50\,\%$.

\paragraph*{Properties of fabricated devices}
The average group velocity was calculated by determining the free spectral range $\Delta f_\text{FSR}$ of resonances that occur within the IDT - waveguide - IDT structures (see Fig.~4 in main text) due to the split-1 style of the IDTs. That is, they act as reflectors, defining a cavity. Since the inverse of the free spectral range is the cavity round trip time $\tau_\text{RT} = 1 / \Delta f_\text{FSR}$, the average group velocity can be calculated if the effective cavity length $l_\text{eff}$ is known. We have taken the effective cavity length to be the distance between the inner edges of the IDTs plus two times the penetration depth $l_p$ of the reflectors, which (for a Bragg reflector or split-1 IDT) is defined as $l_p = a / \abs{r_s}$, where $a = \lambda/2$ and $r_s$ are the finger width and the (complex) reflection coefficient of an individual substrate-finger interface, respectively \cite{Nysten2022}. The reflection cofficient is $r_s = i \cdot C_1 + i \cdot C_2 \cdot h / \lambda$ with $C_1 = 0.02$, $C_2 = 0.8$, $h$ and $\lambda$ being constants related to the electrical (open-circuit) and mechanical reflection coefficient for 128° YX LiNbO$_3$, the height of the reflector finger and the wavelength of the SAW, respectively \cite{Nysten2022}.  

Average transmission was determined by averaging the $S_{21}$ scattering parameter in interval centered at the highest transmission, i.e. the center of the passband. Prior to this averaging process, $S_{21}$ was time-gated to remove the influence of resonances on the determined transmission. Time-gating involves transforming the frequency response to the time domain, removing reflections and capacitive coupling by only selecting responses corresponding to one propagation time through the device and transforming the result back into frequency domain.

\begin{figure}[h]
    \centering
    \includegraphics[scale=1]{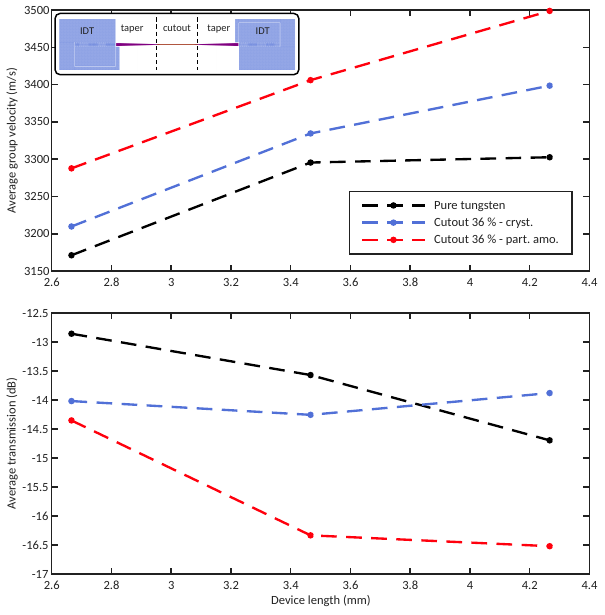}
    \caption{\textbf{Group velocity and transmission through fabricated cutout GeTe and tungsten waveguides:} While the tungsten waveguides show the lowest group velocity and thus the highest effective (acoustic) refractive index, the group velocity in the cutout waveguides is increased due to a reduced confinement of the wave. This leads to a slightly higher loss compared to pure tungsten waveguides. The contrast in group velocity between the amorphous and crystalline states is caused by the crystalline state screening the electric field, causing the group velocity to decrease, while the amorphous state does not significantly affect the wave. Since the conductivity in the amorphous states (see main text Fig.~1a) is slightly shifted toward the acoustoelectric attenuation peak compared to the crystalline states, these states show a lower transmission than their crystalline counterparts. The increase in average group velocity as a function of device length is caused by a reduced effective group velocity within the tapers between the IDTs and the waveguide. Since the taper length is not negligible compared to the waveguide length (each taper being $725\,$\textmu m long), it influences the overall average group velocity, especially for the shorter devices. In case of the GeTe devices, the modulator (cutout) length is $660\,$\textmu m, $1460\,$\textmu m and $2260\,$\textmu m. Inset: sketch of the investigated devices, consisting of two IDTs, two tapers and the main (modulator) cutout waveguide.}
    \label{fig:S5} 
\end{figure}

The resulting data (Fig.~\ref{fig:S5}) show that a pure tungsten waveguide exhibits the lowest group velocity, followed by the crystalline and finally, amorphous cutout waveguide. The difference between the tungsten and crystalline cutout waveguide is explained by the small thickness of the GeTe: mechanically, the wave is only weakly influenced by the GeTe. However, the difference between the amorphous and crystalline waveguide clearly demonstrates the influence of the electrical properties of the GeTe on the SAW propagation through the acoustoelectric effect: in the crystalline state, the electric field is screened, leading to a reduction of the group velocity within the waveguide. The increase in average group velocity for increasing device lengths is caused by the low effective group velocity within the taper. For increasing device lengths, the waveguide within the tapers starts to dominate the overall average group velocity. Since the effective group velocity is larger within the straight waveguide, the average velocity is increasing and expected to converge at a certain device length.

According to Fig.~1 in the main text, amorphous states of GeTe are expected to be lossier than their crystalline counterparts. This is also seen in the data for the loss in the waveguides. Except for the longest waveguides, the transmission through the pure tungsten waveguide is higher than through the crystalline or amorphous cutout waveguide, which is explained by leakage losses due to the reduced confinement of the wave in the cutout region. For the longest device, the crystalline device shows a larger transmission than the pure tungsten waveguide device. This might be explained by fabrication uncertainties such as an imprecise placement of the IDTs next to the waveguide taper, leading to a low transmission through the tungsten waveguide.
\FloatBarrier
\subsubsection*{Switching procedure for MZI programming}

\begin{figure}[h]
    \centering
    \includegraphics[scale=1]{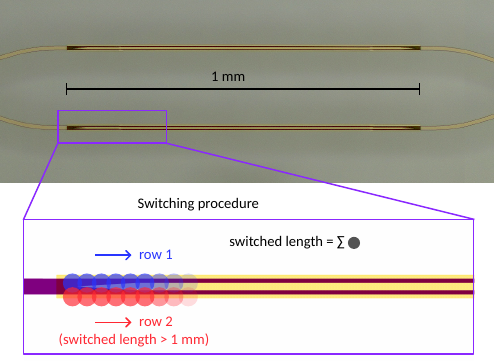}
    \caption{\textbf{Switching procedure for Mach-Zehnder interferometers:} Amorphization and crystallization of the MZI arms is achieved by stitching individual laser spots. Each spot slightly overlaps its neighboring spots to optimize the homogeneity of the switched region. Switched length refers to the accumulated width of the stitched spots. Since the modulators are about $1\,$mm long, switched lengths over $1\,$mm correspond to another row (row 2) of stitched spots added below the first row.}
    \label{fig:S6} 
\end{figure}

The switching procedure shown in main text Fig.~5d is performed by iteratively amorphizing or crystallizing parts of one of the GeTe modulators that are incorporated in the MZI arms. The switched length is simply a measure of the accumulated length during switching. The pulse diameter is large enough to fully switch the PCM within vertical dimension of the cutout region. Since the modulators are about $1\,$mm long, switched lengths exceeding $1\,$mm means that the PCM on top or below of the cutout region is switched (see Fig.~\ref{fig:S6}). Since the mode profile exhibits a displacement next to the waveguide, switching the PCM here can also influence the propagation of the SAW. Yet the PCM in the cutout has the strongest interaction with the SAW and hence dominate its propagation.

\FloatBarrier
\subsubsection*{Material properties used in finite element simulations of surface acoustic waves} \label{sec:mat_prop}
For all isotropic materials the Young's moduli $c$, Poisson's ratios $\nu$ and densities $\varrho$ listed in Table~\ref{tab:mech_props} were used.

\renewcommand{\arraystretch}{1.0} 
\begin{table}[h]
    \centering
    \caption{Mechanical properties at room temperature. The properties are for all unreferenced parameters are those provided in COMSOL Multiphysics or taken to be those of comparable materials. Due to the lack of reliable mechanical properties for GeTe thin films comparable to our thin films, mechanical properties of Ge were used. Since GeTe is very thin ($30\,$nm) compared to the wavelength of the SAW, the influence on the simulation results is negligible in most cases.}
     \label{tab:mech_props}
    \begin{tabular}{|c|c|c|c|} 
    \hline
    Material & $c$ [GPa] & $\nu$ & $\varrho$ [kg/m$^3$] \\ 
    \hline \hline
     Al$_2$O$_3$ (ALD) & 115 \cite{Rontu2018} & 0.22 & 3965 \\
     \hline
    GeTe & 103 & 0.26 & 5323 \\
    \hline
     W & 411 \cite{periodictable_tungsten_data} & 0.28 & 19350 \cite{periodictable_tungsten_data} \\
    \hline
     Al & 70 & 0.33 & 2700 \\
    \hline
    \end{tabular} 
\end{table}
\renewcommand{\arraystretch}{1} 

Since LiNbO$_3$ is highly anisotropic, its elastic stiffness tensor is implemented as a $6x6$ tensor in Voigt notation. In the XYZ coordinate system (trigonal axis aligned with Z-axis) the elastic stiffness tensor $\mathbf{c}_{_\text{XYZ}}$ is given by \cite{Weis1985}

\begin{equation}
    \mathbf{c}_{_\text{XYZ}} = \begin{pmatrix}
    203 & 53 & 75 & 9 & 0 & 0 \\
    53 & 203 & 75 & -9 & 0 & 0 \\
    75 & 75 & 245 & 0 & 0 & 0 \\
    9 & -9 & 0 & 60 & 0 & 0 \\
    0 & 0 & 0 & 0 & 60 & 9 \\
    0 & 0 & 0 & 0 & 9 & 75
\end{pmatrix} \text{GPa}.
\end{equation}

\noindent Rotating this tensor by $-38\,$° around the X-axis (i.e. clockwise) with the rotation matrix \cite{Nysten2022}

\begin{equation} \label{eq:K_rot_mat}
    \mathbf{K}_\text{X} = \begin{pmatrix}
    1 & 0 & 0 & 0 & 0 & 0 \\
    0 & \cos^2(\alpha) & \sin^2(\alpha) & -2\cos(\alpha)\sin(\alpha) & 0 & 0 \\
    0 & \sin^2(\alpha) & \cos^2(\alpha) & 2\cos(\alpha)\sin(\alpha) & 0 & 0 \\
    0 & \cos(\alpha)\sin(\alpha) & -\cos(\alpha)\sin(\alpha) & \cos^2(\alpha)-\sin^2(\alpha) & 0 & 0 \\
    0 & 0 & 0 & 0 & \cos(\alpha) & \sin(\alpha) \\
    0 & 0 & 0 & 0 & -\sin(\alpha) & \cos(\alpha)
\end{pmatrix}
\end{equation}

\noindent transforms the old coordination system XYZ to a new coordinate system X'Y'Z', where the X'-axis is aligned with the surface normal of $128$° YX-cut substrates. As a result of the rotation around the X-axis: $\text{X'}=\text{X}$, $\text{Y} \neq \text{Y'}$. The rotated tensor is then given by 

\begin{align}
    \mathbf{c}_{_\text{128YX}} &= \mathbf{K}_X \cdot \mathbf{c}_{_\text{XYZ}} \cdot {\mathbf{K}_\text{X}}^\text{T} \\
    &= \begin{pmatrix}
    203 & 70.009 & 57.991 & 12.880 & 0 & 0 \\
    70.009 & 194.329 & 90.769 & 9.552 & 0 & 0 \\
    57.991 & 90.769 & 222.133 & 8.579 & 0 & 0 \\
    12.880 & 9.552 & 8.579 & 75.769 & 0 & 0 \\
    0 & 0 & 0 & 0 & 56.928 & -5.048 \\
    0 & 0 & 0 & 0 & -5.048 & 78.072
    \end{pmatrix} \text{GPa}.
\end{align}

For LiNbO$_3$, the piezoelectric tensor $\mathbf{e}_{_\text{XYZ}}$ in the XYZ coordinate system (trigonal axis aligned with Z-axis) in Voigt notation is given by \cite{Nysten2022}

\begin{equation}
    \mathbf{e}_{_\text{XYZ}} = \begin{pmatrix}
    0 & 0 & 0 & 0 & 3.7 & -2.5 \\
    -2.5 & 2.5 & 0 & 3.7 & 0 & 0 \\
    0.2 & 0.2 & 1.3 & 0 & 0 & 0
\end{pmatrix} \text{C}\,\text{m}^{-2}
\end{equation}

\noindent Rotating this tensor by $-38\,$° around the X-axis (i.e. clockwise) with the rotation matrices $\mathbf{K}_\text{X}$ (\eqref{eq:K_rot_mat}) and \cite{Nysten2022}

\begin{equation} \label{eq:R_rot_mat}
    \mathbf{R}_\text{X} = \begin{pmatrix}
    1 & 0 & 0 \\
    0 & \cos(\alpha) & -\sin(\alpha) \\
    0 & \sin(\alpha) & \cos(\alpha)
    \end{pmatrix}
\end{equation}

\noindent yields the tensor for the $128$° YX-cut \cite{Nysten2022}:   

\begin{align}
     \mathbf{e}_{_\text{128YX}} &= \left(\mathbf{K}_\text{X} \cdot \mathbf{e}_{_\text{XYZ}}^\text{T} \cdot \mathbf{R}_\text{X}^\text{T} \right)^\text{T}\\
     &= \begin{pmatrix}
    0 & 0 & 0 & 0 & 4.456 & 0.297 \\
    -1.851 & 4.438 & -1.544 & 0.091 & 0 & 0 \\
    1.692 & -2.672 & 2.322 & 0.604 & 0 & 0
    \end{pmatrix} \text{C}\,\text{m}^{-2}.
\end{align}

\noindent A density of $4700\,$kg$\,$m$^{-3}$ was used for LiNbO$_3$.

In eigenmode studies, conducting thin films, such as crystalline GeTe or tungsten, were simulated by using the floating potential boundary condition. In frequency domain simulations, the conductivity can be defined through a complex permittivity. In COMSOL, this is defined as $1-1i \cdot \sigma/(2 \pi f \epsilon_0)$, with $\sigma$ being the conductivity. For these simulations, the electrical properties of GeTe were determined by depositing GeTe on an insulating SiO$_2$ substrate and measuring the sheet conductivity using a four-point probe. For an amorphous state (as-deposited), a conductivity of $\sigma = 6.58 \cdot 10^{-2}\,$S/m and for the hot plate crystallized state a conductivity of $\sigma = 1.11 \cdot 10^{5}\,$S/m was determined. For tungsten, $\sigma = 2 \cdot 10^{7}\,$S/m \cite{periodictable_tungsten_data} was used.
\FloatBarrier

\end{document}